\documentclass[12pt]{article}
\usepackage[cp866]{inputenc}
\usepackage{amssymb}
\usepackage{amsmath}
\usepackage{amsfonts}

\usepackage{xcolor}

\usepackage{graphicx} % пакет для работы со вставкой рисунков
\usepackage{geometry} % пакет для установки размеров страницы

\usepackage{cite}

\newcommand{\red}[1]{\textcolor{red}{#1}}

\begin{document}

\author{M.I. Kalinin}
\title{Incompleteness of the system of defining equations
in the International System of Units}
\date{}
\maketitle

\noindent
Research Center for Applied Metrology --- Rostest. Moscow, Russia

\noindent
E-mail: mikhailik@rostest.ru

\thispagestyle{empty}%

\begin{abstract}

\noindent %

In 2018, at the 26th General Conference on Weights and Measures (CGPM), new definitions for the seven base units of the International System of Units (SI) were adopted. These units are defined through the exact values of seven physical constants, which are called defining constants. The set of values of these constants is considered in the SI as a system of defining equations for the seven base units. The solution to this system provides the definition of the base SI units through exact (uncertainty-free) values of the defining constants. The analysis showed that the adopted system of seven defining equations contains not seven, but eight SI units. The eighth unit, the steradian, is incorporated into the definition of the quantity luminous efficacy, which in turn defines the base unit, the candela. This system of equations is incomplete; it is impossible to express the eight units in terms of the seven defining constants. This system of equations is incomplete; it is impossible to express the eight units solely in terms of the seven defining constants. To supplement this system, it is proposed to include the radian among the base units of the SI. It is defined by the equation $\Phi=2\pi\, \mathrm{rad}$, where $\Phi$ is the value of a plane angle corresponding to a full rotation of one of its sides relative to the other. By including $\Phi$ in the set of defining constants for the SI base units, and taking into account that the steradian is a derived unit equal to the square of the radian, we obtain a complete system of eight defining equations for the eight SI base units.

\end{abstract}


\section{Introduction}

% A Brief history of the evolution of angles in the SI.

\label{history}

The SI, adopted in 1960 at the 11th CGPM, was based on a principle proposed in 1832 by the German mathematician Carl Gauss. According to this principle, all known units of measurement were divided into two classes: base units and derived units. The first class contains the minimum number of base units through which all derived units can be expressed using mathematical formulas. Base units are independent of one another and have independent dimensions. The dimensions of derived units are determined by the dimensions of the base units using mathematical expressions that relate them.

Initially, the SI included six dimensionally independent base units: the meter, kilogram, second, ampere, degree of Kelvin\footnote{In 1967, at the 13th CGPM, the name "kelvin" was adopted for the unit of thermodynamic temperature instead of the name "degree Kelvin".}, and candela. In 1971, the mole -- a unit for the amount of substance used in chemistry -- was added to the class of base units. The mole is also considered to be dimensionally independent of the other base SI units. All other known SI units were to constitute a class of derived units.

However, scientists were unable to reach a consensus regarding the status of the units for plane and solid angles -- the radian and the steradian -- so they were placed into a separate class "Supplementary units." In 1995, at the 20th CGPM, it was decided to interpret the radian and the steradian as dimensionless derived units, equal to the dimensionless number one.

While at the beginning of the 20th century units of measurement were linked to various macroscopic objects, the further development of science led to more precise definitions and methods for realizing these units, based on the constants of physical interactions and the parameters of stable elementary particles. In 1983, scientists adopted a fundamentally new approach to defining the unit of length. Instead of explicitly defining the meter in terms of electromagnetic wavelengths, as had previously been the case, they proposed fixing the exact value of the speed of light in a vacuum and defining the meter as the distance traveled by light in a vacuum in 1/299,792,458 of a second.

With this redefinition of the meter, the accuracy of length measurements became equal to the accuracy of time measurement, which in the early 1980s was one to two orders of magnitude higher than the accuracy of length measurement. The success of this principle for defining the SI unit raised the question of redefining other base units by fixing exact values for the corresponding physical constants. Let us explain the essence of this method.

\section{The system of defining equations}

\label{def-equations}

Currently, seven units are adopted as the base units in the SI: second (s), meter (m), kilogram (kg), ampere (A), kelvin (K), mole (mol), and candela (cd). To define them, seven of the most fundamental constants from the fields of physics to which these seven units relate were selected:

\begin{center}
\begin{tabular}{lrp{9cm}}
  
$\Delta_{\nu_{\mathrm {Cs}}}$ & --- & the unperturbed ground state hyperfine transition frequency of the caesium 133 atom, \\[2pt]

$c$ & --- & the speed of light in vacuum,  \\[2pt]

$h$ & --- & the Planck constant, \\[2pt]

$e$ & --- & the elementary charge,  \\[2pt]

$k$ & --- &  the Boltzmann constant,  \\[2pt]

$N_{\mathrm A}$ & --- & the Avogadro constant,  \\[2pt]

$K_{\mathrm {cd}}$ & --- & the luminous efficacy of monochromatic radiation of frequency $540\times10^{12}$ Hz, where Hz = s$^{-1}$. 
 
\end{tabular}

\end{center}

Over the course of several years, the values of these constants were measured using the most precise methods on unique installations. And when, finally, the highest measurement accuracies were achieved, the resulting values of these constants were recorded in the SI as exact, having no uncertainty \cite{Mohr-CODATA_2017, Newell- CODATA_2017}:

\begin{equation}
\label{seven-const} 
\left. \begin{array}{lcl}
  
\Delta_{\nu_{\mathrm{Cs}}} & = & 9\,192\,631\,770\ {\mathrm s}^{-1}, \\[3pt]

c & = & 299\,792\,458\ \mathrm {m}\,{\mathrm s}^{-1},  \\[3pt]

h & = & 6,626\,070\,15\times10^{-34}\, \mathrm{kg}\,\mathrm{m}^2\,\mathrm{s}^{-1}, \\[3pt]

e & = & 1,602\,176\,634\times10^{-19}\ \mathrm{A}\,{\mathrm s}^{-1},  \\[3pt]

k & = &  1,380\,649\times10^{-23}\ \mathrm{K}^{-1}\,\mathrm{kg}\,\mathrm{m}^2\,\mathrm{s}^{-2},  \\[3pt]

N_{\mathrm A} & = & 6,022\,140\,76\times10^{23}\ \mathrm{mol}^{-1},  \\[3pt]

K_{\mathrm {cd}} & = & 683\ \mathrm{cd}\,\mathrm{\red{sr}}\,\mathrm{kg}^{-1}\, \mathrm{m}^{-2}\,\mathrm{s}^3. 
 
\end{array} \right\}
\end{equation}

%\vspace{2cm}

At the 26th CGPM in 2018, this set of constant values was adopted as the system of defining equations for the seven base units of the SI. Its solution should define these units in terms of the chosen defining constants.

Everything would be fine if angles hadn't interfered with these definitions. If one examines the system of equations \eqref{seven-const} more closely, it can be seen that, in addition to the seven base units, it also includes the unit for solid angle -- the steradian (highlighted in red). As a result, we have a system of seven equations \eqref{seven-const} involving eight SI units and seven defining constants. Its solution \eqref{seven-units} for the seven base units depends not only on the seven defining constants but also on the derived unit, the steradian:

\begin{equation}
\label{seven-units} 
\left. \begin{array}{lcl}
  
1\, {\mathrm s} & = & \dfrac{9\,192\,631\,770}{\Delta_{\nu_{\mathrm{Cs}}}}, \\[12pt]

1\, {\mathrm m} & = & \dfrac{9\,192\,631\,770}{299\,792\,458}\cdot \dfrac{c}{\Delta_{\nu_{\mathrm{Cs}}}},  \\[12pt]

1\, \mathrm{kg} & = & \dfrac{299\,792\,458^2}{(6,626\,070\,15\times10^{-34})\,   (9\,192\,631\,770)}\cdot\dfrac{h\,\Delta_{\nu_{\mathrm{Cs}}}}{c^2} , \\[12pt]

1\,{\mathrm{A}} & = & \dfrac{e\,  \Delta_{\nu_{\mathrm{Cs}}}} {(9\,192\,631\,770)\,(1,602\,176\,634 \times10^{-19})}\ ,  \\[12pt]

1\,{\mathrm{K}} & = & \dfrac{1,380\,649\times10^{-23}} {(6,626\,070\,15\times10^{-34}) (9\,192\,631\,770)}\cdot \dfrac{h\,\Delta_{\nu_{\mathrm{Cs}}}}{k}\ ,  \\[12pt]

1\, \mathrm{mol} & = & \dfrac{6,022\,140\,76\times10^{23}} {N_{\mathrm A}}\ ,  \\[8pt]

1\,\mathrm{cd} & = & \dfrac{(\Delta_{\nu_{\mathrm{Cs}}})^2\,h\, K_{\mathrm {cd}}\, \mathrm{\red{sr}}^{-1} } {(6,626\,070\,15\times10^{-34})\, (9\,192\,631\,770)^2\cdot683}.

\end{array} \right\}
\end{equation}

To obtain a complete system that allows for a unique solution for all base SI units, it is necessary either to exclude the steradian from system \eqref{seven-const} in some way, or to add another defining constant along with a corresponding defining equation that relates it to the steradian.

\section{Top-up of the system of  defining equations}
\label{augmentation}
 
The incompleteness of the defining system \eqref{seven-const} is linked to the incompleteness of the set of base SI units itself. This incompleteness stems from an erroneous interpretation of the plane angle as a dimensionless derived quantity \cite{ccu-7_1980, cipm-69_1980}, the unit of which is the radian, defined by the formula 1 rad = 1 m/m = 1 \cite{Brochure}. At the same time, the unit of solid angle -- the steradian -- is also defined as the dimensionless number one, though of a different type:  1 sr = 1 m$^2$/m$^2$ = 1. Substituting such a steradian into the defining equations formally closes the system \eqref{seven-const}.
 
However, this status of angles and their units has long been a subject of numerous objections. In recent years, an increasing number of works have appeared that argue that plane and solid angles are dimensional quantities, and that their units are not the dimensionless number one, but rather specific angles of defined size (the radian and the steradian); see, for example, [6--15].

In \cite{Emerson}, it is pointed out that a plane angle, being a local physical object, cannot be characterized by non-local quantities, such as the ratio of two lengths. In \cite{Kalinin_2019,Kalinin_2025,Kalinin_2026}, it is shown that a plane angle is a dimensional quantity that does not depend on any other quantities. This implies that the physical quantity plane angle, denoted here as $\varphi$, cannot be a derived quantity. Consequently, the unit of plane angle, the radian, does not depend on any other units and cannot be a derived unit. In other words, the radian can only be a base unit within the SI system. As shown in \cite{Kalinin_2019}, the radian is defined by the equation $1\,\mathrm{rad} = \Phi/2\pi$, where $\Phi$ is the plane angle corresponding to a full rotation of one side of the angle relative to the other. 

It is also shown in \cite{Kalinin_2019} that solid angle is a derived quantity, quadratic in terms of plane angle. Its unit, the steradian, is a derived unit equal to the square of the radian. Clearly, the defining constant for the unit of plane angle must be the quantity $\Phi$, and the defining equation for the radian must be the equality $\Phi = 2\pi\,\mathrm{rad}$.

Thus, to resolve the issue of the incompleteness of the system of defining equations, it is necessary to include the radian in the set of SI base units. By replacing the steradian with $\mathrm{rad}^2$ in the seventh equation of system \eqref{seven-const} and adding the defining equation for the radian, we obtain a closed system \eqref{eight-const} of eight defining equations for the eight SI base units: the second, meter, kilogram, ampere, kelvin, mole, radian, and candela.

%\vspace{2cm}

\begin{equation} 
\label{eight-const}
\left. \begin{array}{lcl}
  
\Delta_{\nu_{\mathrm{Cs}}} & = & 9\,192\,631\,770\ {\mathrm s}^{-1}, \\[3pt]

c & = & 299\,792\,458\ \mathrm {m}\,{\mathrm s}^{-1},  \\[3pt]

h & = & 6,626\,070\,15\times10^{-34}\, \mathrm{kg}\,\mathrm{m}^2\,\mathrm{s}^{-1}, \\[3pt]

e & = & 1,602\,176\,634\times10^{-19}\ \mathrm{A}\,{\mathrm s}^{-1},  \\[3pt]

k & = &  1,380\,649\times10^{-23}\ \mathrm{K}^{-1}\,\mathrm{kg}\,\mathrm{m}^2\,\mathrm{s}^{-2},  \\[3pt]

N_{\mathrm A} & = & 6,022\,140\,76\times10^{23}\ \mathrm{mol}^{-1},  \\[3pt]

\Phi & = & 2\pi\, \mathrm {rad},    \\[3pt]

K_{\mathrm {cd}} & = & 683\ \mathrm{cd}\,\red{\mathrm{rad}^2}\,\mathrm{kg}^{-1}\, \mathrm{m}^{-2}\,\mathrm{s}^3.    \\[3pt] 
 
\end{array} \right\}
\end{equation}

The solution to this system is of the form

\begin{equation}
\label{eight-units} 
\left. \begin{array}{lcl}
  
1\, {\mathrm s} & = & \dfrac{9\,192\,631\,770}{\Delta_{\nu_{\mathrm{Cs}}}}, \\[12pt]

1\, {\mathrm m} & = & \dfrac{9\,192\,631\,770}{299\,792\,458}\cdot \dfrac{c}{\Delta_{\nu_{\mathrm{Cs}}}},  \\[12pt]

1\, \mathrm{kg} & = & \dfrac{299\,792\,458^2}{(6,626\,070\,15\times10^{-34})\,   (9\,192\,631\,770)}\cdot\dfrac{h\,\Delta_{\nu_{\mathrm{Cs}}}}{c^2} , \\[12pt]

1\,{\mathrm{A}} & = & \dfrac{e\,  \Delta_{\nu_{\mathrm{Cs}}}} {(9\,192\,631\,770)\,(1,602\,176\,634 \times10^{-19})}\ ,  \\[12pt]

1\,{\mathrm{K}} & = & \dfrac{1,380\,649\times10^{-23}} {(6,626\,070\,15\times10^{-34}) (9\,192\,631\,770)}\cdot \dfrac{h\,\Delta_{\nu_{\mathrm{Cs}}}}{k}\ ,  \\[12pt]

1\, \mathrm{mol} & = & \dfrac{6,022\,140\,76\times10^{23}} {N_{\mathrm A}}\ ,  \\[8pt]

1\,\mathrm{rad} & = & \dfrac{\Phi}{2\pi}\ ,  \\[8pt]

1\,\mathrm{cd} & = & \dfrac{4\pi^2(\Delta_{\nu_{\mathrm{Cs}}})^2\,h\, K_{\mathrm {cd}}\, \Phi^{-2} } {(6,626\,070\,15\times10^{-34})\, (9\,192\,631\,770)^2\ 683}.

\end{array} \right\}
\end{equation}

This decision defines the eight base SI units, including the radian, solely in terms of eight defining constants with corresponding numerical coefficients.

\section{Conclusion}

The analysis of the system of seven defining equations \eqref{seven-const} for the SI base units has shown that this system is incomplete. In addition to the seven base units, it includes an eighth unit -- the steradian -- which is a derived unit. It is impossible to express eight units solely in terms of seven defining constants using only seven equations. The number of equations in the system must be equal to both the number of units included in it and the number of defining constants.

The article proposes to  resolve the problem of the incompleteness of the system of defining equations in the following way:

1. The set of seven base SI units is supplemented by the unit for plane angle, the radian, which possesses its own non-zero dimension, independent of the dimensions of the other units.

2. The unit of plane angle is defined by the relation $\Phi =  2\pi\,
\mathrm{rad}$, where $\Phi$ is a plane angle corresponding to a full rotation of one side of the angle relative to the other.

3. In the SI, the unit of solid angle, the steradian is considered as a derived unit of non-zero dimension, quadratic in terms of the radian.

4. In the defining equation for $K_{\mathrm{cd}}$ in \eqref{seven-const}, the steradian is expressed in terms of the radian: 1 sr = 1 rad$^2$.

5. The seven defining equations \eqref{seven-const} are supplemented by a defining equation for the radian, $\Phi =  2\pi\,\mathrm{rad}$.

The result is a closed system of eight defining equations for the eight base SI units: the second, meter, kilogram, ampere, kelvin, mole, radian, and candela. The solution to system \eqref{eight-units} can be expressed uniquely in terms of only eight defining constants: $\Delta_{\nu_{\mathrm{Cs}}}$, $c$, $h$, $e$, $k$, $N_{\mathrm A}$, $\Phi$, and $K_{\mathrm {cd}}$.

\end{document}